\documentclass[a4paper, 10pt, twocolumn]{article} 
\usepackage[british]{babel}
\usepackage{microtype}
\usepackage{amsmath,amsfonts,amsthm}
\usepackage[svgnames,table]{xcolor}
\definecolor{GammaDarkGreen}{rgb}{0.113,0.278,0.2745}
\definecolor{GammaCharcoal}{rgb}{0.0706, 0.0706, 0.0706}
\definecolor{GammaRed}{HTML}{B71325}
\definecolor{GammaGreen}{HTML}{004846}
\usepackage{booktabs}
\usepackage{lastpage}
\usepackage{graphicx}
\usepackage{enumitem}
\setlist{leftmargin=*,itemsep=0.4ex,parsep=0ex,topsep=0.8ex,partopsep=0ex}
\setlist[itemize]{label=\color{GammaRed}$\triangleright$}
\usepackage{sectsty}
\chapterfont{\normalfont\Large\color{GammaRed}}
\sectionfont{\normalfont\Large\color{GammaRed}}
\subsectionfont{\normalfont\large\color{GammaCharcoal}}
\subsubsectionfont{\normalfont\normalsize\color{GammaGreen}}

\usepackage{subfig}

\usepackage{caption}
\DeclareCaptionLabelFormat{abbrevfig}{\color{GammaRed}Fig.\ #2}
\DeclareCaptionLabelFormat{abbrevtab}{\color{GammaRed}Tab.\ #2}
\usepackage[pdftex]{hyperref}
\pdftrailerid{}
\hypersetup{colorlinks=true,linkcolor=GammaDarkGreen,citecolor=GammaDarkGreen,filecolor=GammaDarkGreen,urlcolor=GammaDarkGreen}

\addto\extrasenglish{%
}

\usepackage{geometry}
\usepackage[utf8]{inputenc}
\usepackage[T1]{fontenc}
\IfFileExists{nimbusmononarrow.sty}{\usepackage{nimbusmononarrow}}{}
\usepackage{tgheros}
\usepackage{sansmath}
\usepackage{fancyhdr}
\usepackage{titling}

\newcommand{\authorstyle}[1]{{\large\color{GammaCharcoal}#1}}
\newcommand{\institution}[1]{{\footnotesize\itshape\color{GammaDarkGreen}#1\/}}
\newcommand{\onbehalf}[1]{{\large\color{GammaCharcoal}#1}}

\pretitle{%
    \noindent
    \begin{minipage}[t]{0.63\textwidth}\vspace{20pt}
        \LARGE\color{GammaRed}
}

\posttitle{%
    \end{minipage}%
    \hfill
    \begin{minipage}[t]{0.33\textwidth}\vspace{-50pt}
        \raggedleft
        \includegraphics[width=\linewidth]{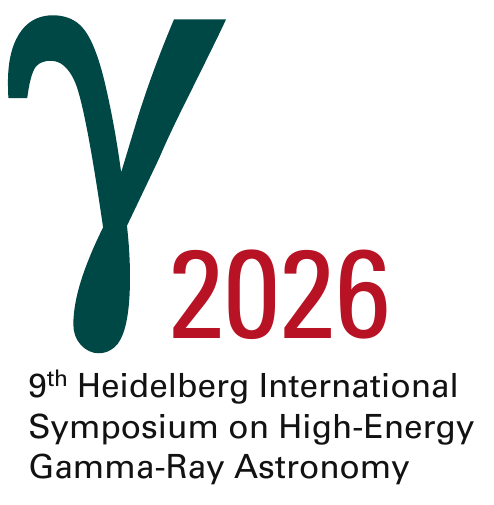}
    \end{minipage}%
}

\preauthor{\color{GammaDarkGreen}}
\postauthor{}
\predate{\begin{flushleft}\large\color{GammaRed}}
\postdate{\par\end{flushleft}}

\usepackage{lettrine}
\usepackage{xstring}
\newcommand{\initial}[1]{\lettrine[lines=2,findent=4pt,nindent=0pt]{\color{GammaRed}\emph{#1}}{}}
\newcommand{\lettrineabstract}[1]{\StrLeft{#1}{1}[\firstletter]\initial{\firstletter}\emph{{\StrGobbleLeft{#1}{1}}}}

\usepackage[backend=bibtex,style=numeric-comp,sorting=none,giveninits=true,citestyle=numeric]{biblatex}
\usepackage[autostyle=true]{csquotes}
\usepackage{amssymb}

\AtEveryBibitem{\ifentrytype{article}{\clearfield{title}}{}}

\title{
    The GRAMS Project: A Next-Generation Mission for Gamma-Ray and Antimatter Studies
}

\author{
	\authorstyle{S.~Tandon\textcolor{GammaDarkGreen}{\textsuperscript{1}} \onbehalf{for the GRAMS Collaboration}}
	\newline\newline
    {\footnotesize
        \textsuperscript{\color{GammaDarkGreen}1}\institution{Physics Department, Columbia University, New York, NY 10027, USA}
    }\\
}

\date{30th December 2026}
\newcommand{\website}{\href{https://plan.events.mpg.de/event/543/}{Proceedings of the 9th Heidelberg Gamma-Ray Symposium}} 

\begin{document}
\sansmath\maketitle
\thispagestyle{fancy}

\lettrineabstract{GRAMS (Gamma-Ray and AntiMatter Survey) is a NASA-supported mission designed to carry out both MeV gamma-ray observations and searches for indirect signatures of dark matter. Making use of cost-effective, scalable LArTPC (Liquid Argon Time Projection Chamber) technology, GRAMS can provide unprecedented sensitivity to gamma rays in the under-explored ``MeV gap,'' a crucial window for studying highly energetic, multi-messenger phenomena, including supernova remnants, neutron star mergers, gamma-ray bursts, and active galactic nuclei. The GRAMS LArTPC functions as both a Compton telescope and a 3D particle tracking detector, providing fine spatial and energy resolution. GRAMS has been funded by NASA for a prototype balloon flight (pGRAMS), slated to launch from Tucson, Arizona in 2027. In this contribution, we provide an overview of the GRAMS detection technique and mission progress, and present simulation-based sensitivity estimates to MeV gamma rays for a pGRAMS-scale detector on an ultra-long-duration balloon flight.}

\section{Introduction}
\begin{figure*}
    \centering
    \includegraphics[width=\textwidth]{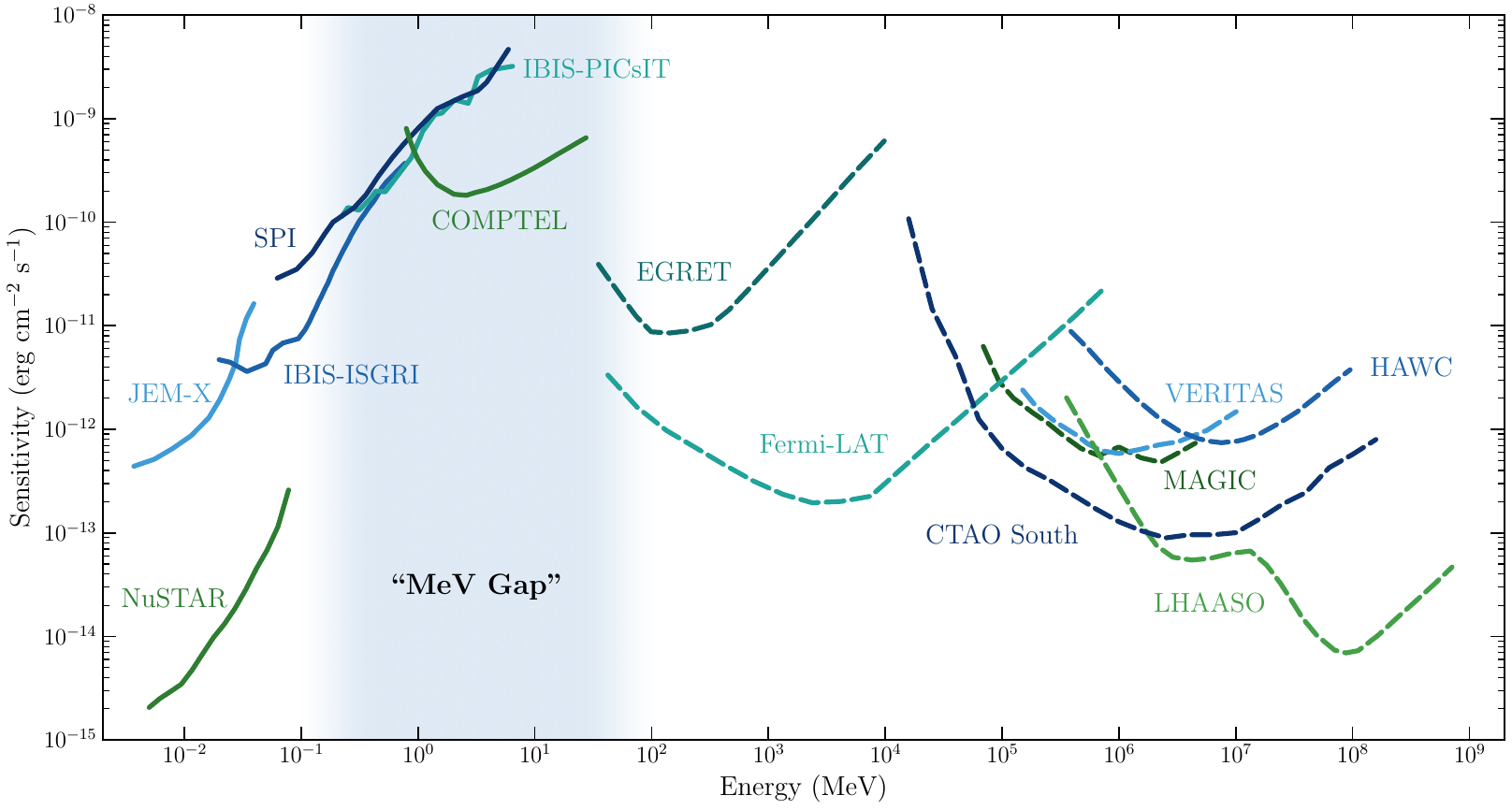}
    \caption{The ``MeV gap'' in continuum sensitivity among the current high-energy instrumental landscape. Solid curves correspond to 3$\sigma$ sensitivities while dashed curves are 5$\sigma$. The majority of the curves are adapted from \cite{deangelis}, while the Fermi-LAT, NuSTAR, and CTAO South curves are from \cite{pass8}, \cite{harrison2013}, and \cite{ctao_prod6}, respectively.}
    \label{fig:mevgap}
\end{figure*}

More than 25 years have elapsed since COMPTEL, the Compton telescope aboard NASA's Compton Gamma-Ray Observatory (CGRO), last observed the sky at MeV gamma-ray energies \cite{comptel}. In the time since, instrumentation in the adjacent X-ray and GeV--TeV gamma-ray bands has improved steadily, but continuum sensitivity in the 0.1--100~MeV photon energy range has lagged behind by two to three orders of magnitude (Figure~\ref{fig:mevgap}). This lack of instrumental sensitivity to soft-to-medium-energy gamma rays is commonly referred to as the ``MeV gap''.

The slow pace of development in the MeV gap reflects not a lack of scientific interest but rather the difficulty of experimentally probing this band. MeV photons are absorbed high in the atmosphere and lack the energy to initiate observable air showers, so they must be detected directly in space. Photons of energies $\sim$0.1--10~MeV are particularly difficult to reconstruct, as they interact with matter primarily through Compton scattering, requiring precise energy and spatial resolution of small energy depositions. Moreover, the high on-orbit background flux at these energies can overwhelm astrophysical signals \cite{preflightCOSI}, so effective background rejection is essential for any instrument to achieve sufficient sensitivity. 

Despite these challenges, broad efforts are now underway to close the gap. NASA's Compton Spectrometer and Imager (COSI) is a Small Explorer mission slated for launch in 2027, intended to survey the full sky at 0.2--5~MeV using germanium cross-strip detectors \cite{cosi}. Other semiconductor-based designs include NASA's proposed AMEGO-X \cite{AMEGO} mission and the European newASTROGAM concept \cite{newASTROGAM}. Gaseous or liquid noble time projection chambers (TPCs) offer a cost-effective and scalable alternative \cite{SMILE, megat}, enabling larger effective areas while maintaining the energy and angular resolution necessary for Compton imaging.

The Gamma-Ray and AntiMatter Survey (GRAMS), an ongoing NASA and JAXA initiative, is pursuing this approach using a liquid argon TPC (LArTPC) \cite{gramspaper}. LArTPCs are a mature particle tracking technology, already widely deployed in ongoing and future underground dark matter and neutrino experiments \cite{reviewofLArTPCs}. By bringing this technology onto balloon- and space-borne platforms, GRAMS will serve as a dual-purpose observatory, capable not only of surveying the MeV gamma-ray sky through Compton imaging, but also of searching for low-energy cosmic antimatter as an indirect signature of dark matter annihilation or decay. In this contribution, we focus on the potential of GRAMS to meaningfully advance gamma-ray astronomy toward a new era of MeV science.

\section{MeV Science}
The MeV sky harbors a wide range of extreme Galactic and extragalactic phenomena. Gamma-ray bursts (GRBs), compact-object mergers, core-collapse supernovae, magnetar flares, tidal disruption events, gamma-ray binaries, and blazar jets all produce, or are predicted to produce, characteristic emission in the 0.1--100~MeV range \cite{mevscience}. Many of these are the same systems driving current interest in PeVatron science and transient and multi-messenger astronomy. The MeV band additionally encodes unique diagnostic signatures, including the 511~keV line of electron--positron annihilation \cite{511kev}, nuclear decay lines from freshly synthesized elements and $r$-process ejecta \cite{mgf}, and spectral features that distinguish hadronic from leptonic emission in cosmic-ray accelerators \cite{cascade, megat}. 

Among the findings of COMPTEL's nine years in orbit are several early indications of this scientific potential. COMPTEL's first source catalog, based on five years of data, reported 32 steady sources and 31 GRBs \cite{comptelcat}. The steady sources include well-known Galactic accelerators such as Cygnus~X-1, LS~5039, LS~I~+61~303 \cite{lsI, ls5039}, ten active galactic nuclei (including the first luminous ``MeV blazars''), extended emission from the Vela and Cygnus regions, and a handful of yet-to-be identified MeV-bright emitters. Despite these pioneering discoveries, these $\sim$30 steady sources contrast sharply with the $>$7000 detected by Fermi-LAT in the adjacent higher energy band \cite{5fgl}.

\section{GRAMS Detection Technique}
\begin{figure}[h]
    \centering
    \includegraphics[width=8.3cm]{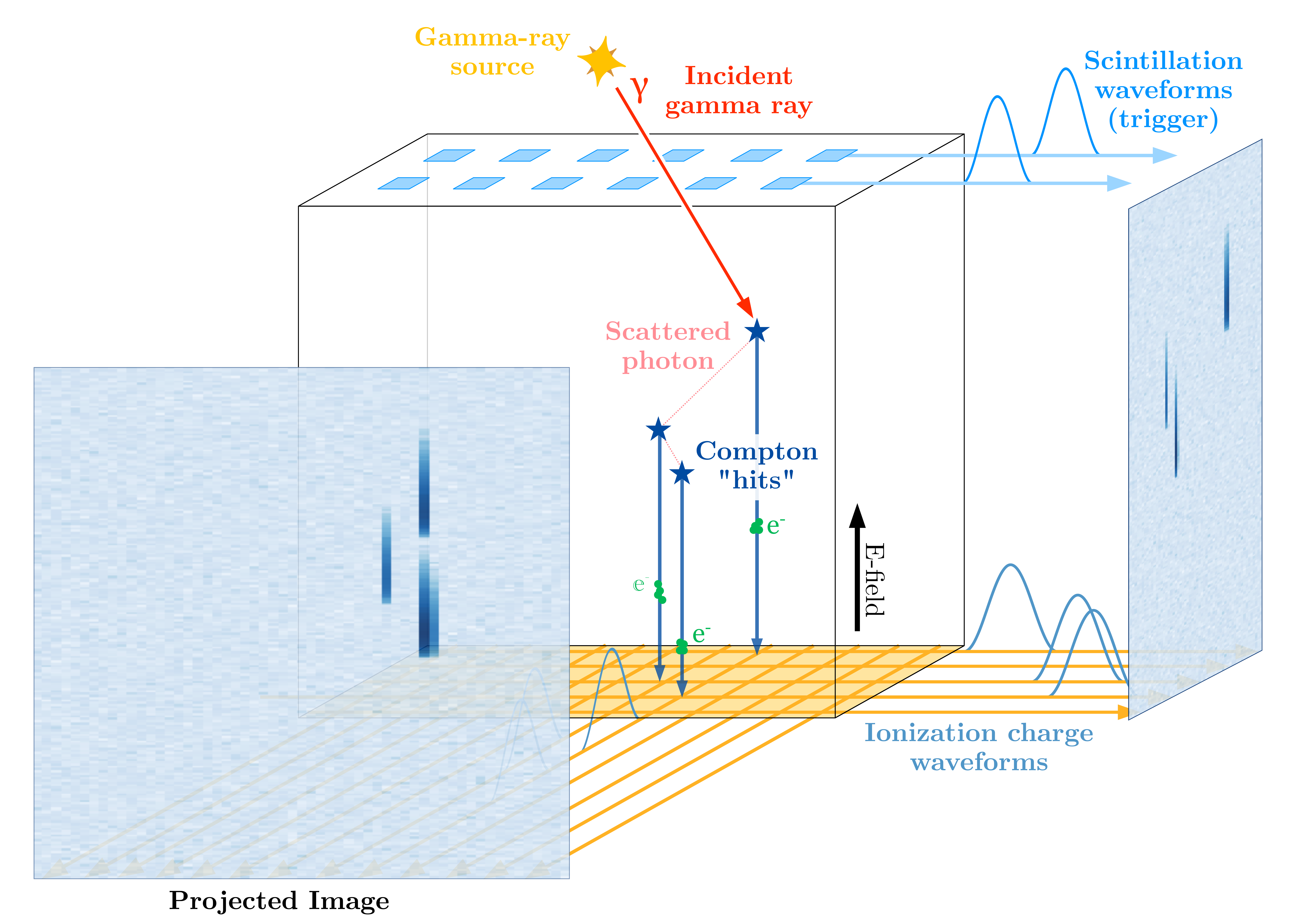}
    \caption{Schematic portraying the GRAMS detection concept for Compton imaging. Projected images are charge waveform-level displays from Compton interactions simulated with GramsSim (Section~\ref{sec:simulation}).}
    \label{fig:detection}
\end{figure}

The GRAMS detection technique leverages the rich, multimodal dataset of a LArTPC to track Compton scatters. When an incident gamma ray scatters off an electron within the active argon volume, the recoil electron is energetic enough to ionize argon atoms along its path. Argon atoms excited by this interaction produce scintillation light, which is read out by silicon photomultipliers (SiPMs) and used to trigger the event readout. The freed ionization electrons are drifted by an applied electric field toward a pixelated copper anode, creating a two-dimensional projection of the charge deposition. The time it takes for the ionization electrons to drift to the anode, measured relative to the trigger timestamp, provides a third spatial coordinate, allowing for a full three-dimensional reconstruction of charge depositions in the detector (Figure~\ref{fig:detection}).

The localized charge depositions from Compton scatters are used to reconstruct the energy of the incident gamma ray and constrain its origin to a ring, or ``Compton cone'', on the sky. As more gamma rays are detected from a particular source, these rings overlap, localizing the source with increasing accuracy.

Charged-particle background is rejected using an anti-coincidence time-of-flight (ToF) system of scintillator paddles surrounding the detector. The dominant neutral backgrounds are atmospheric and albedo gamma rays and neutrons \cite{preflightCOSI}. Because LArTPCs also record scintillation light, neutron-induced nuclear recoils can uniquely be rejected using pulse-shape discrimination, as has been demonstrated in dark matter TPC experiments \cite{boulay}. The remaining gamma-ray backgrounds are suppressed through event selection during Compton reconstruction.

To increase reconstruction efficiency and reduce trigger deadtime, the active liquid argon volume is divided into a grid of optically isolated cells, such that scintillation flashes from independent interactions can be distinguished from one another. This architecture, combined with the low cost of argon and minimal dead volume, makes the GRAMS detector readily scalable to large effective areas.

\section{Mission Status and Timeline}
In July 2023, the GRAMS collaboration carried out an engineering balloon flight (eGRAMS) from the JAXA Taiki Aerospace Research Field, demonstrating the first-ever stratospheric operation of a LArTPC \cite{eGRAMS}. Roughly 0.5 million events, including cosmic-ray and gamma-ray candidates, were captured during the $\sim$3 hour flight using a small $10\times10\times10~\mathrm{cm}^3$ TPC with three charge channels and one light sensor. In 2025, an antiproton test at J-PARC validated the LArTPC response and antiparticle identification capabilities, a necessary step toward the indirect dark matter search aspect of the GRAMS mission \cite{antiproton}. 

\begin{figure*}
    \centering
    \includegraphics[width=0.95\textwidth]{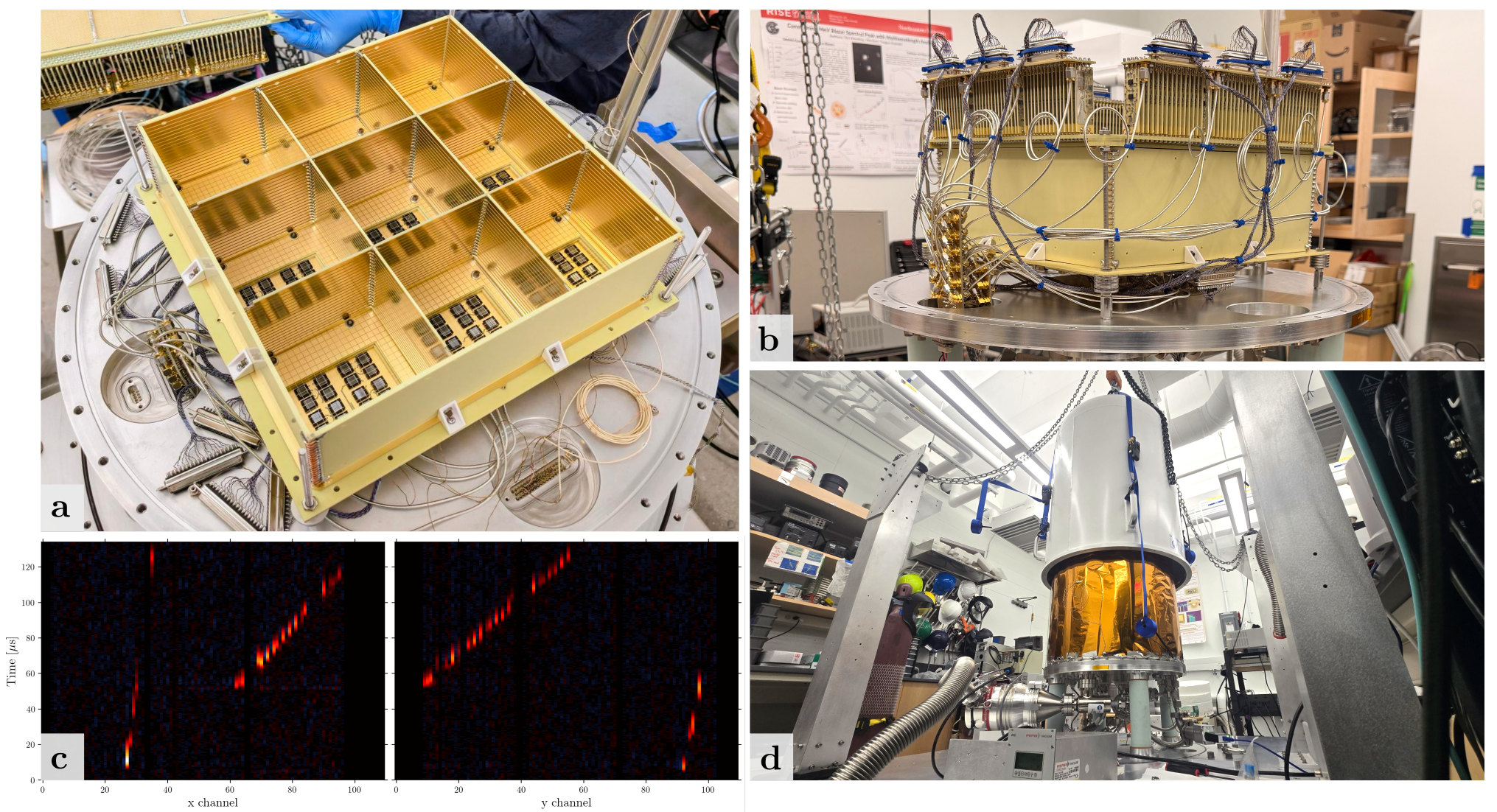}
    \caption{Images from ongoing pGRAMS detector integration work at Northeastern University: \textbf{a).}~Interior view of the TPC, showing nine optically isolated cells, SiPM sensors, and a cathode mesh \textbf{b).}~Exterior view of the TPC, with 180 preamplifiers routing charge signals toward the bottom cryostat flange \textbf{ c).}~Rare coincident crossing muon event in LArTPC, captured via a light-triggered readout of the charge signals during a ground test \textbf{d).}~Cryostat and suspended vacuum jacket integrated onto the gondola, partially assembled.}
    \label{fig:pgramsfigure}
\end{figure*}

A prototype balloon flight (pGRAMS) is now slated to launch in 2027 from World View Enterprises in Tucson, Arizona. The pGRAMS instrument is a LArTPC with a $30\times30\times10~\mathrm{cm}^3$ active volume, read out by 180 charge electrodes and 36 light channels \cite{JCProceeding}. pGRAMS aims to further validate LArTPC performance in flight, track charged particles, and reconstruct Compton scatters. The detector is currently being integrated at Northeastern University (Figure~\ref{fig:pgramsfigure}). The pGRAMS flight will be the precursor to several science-driven ultra-long-duration balloon (ULDB) campaigns starting in 2029, and, ultimately, a satellite mission in the 2030s \cite{gramspaper}.

\section{Projected Performance}
\begin{figure}[h]
    \centering
    \includegraphics[width=8.3cm]{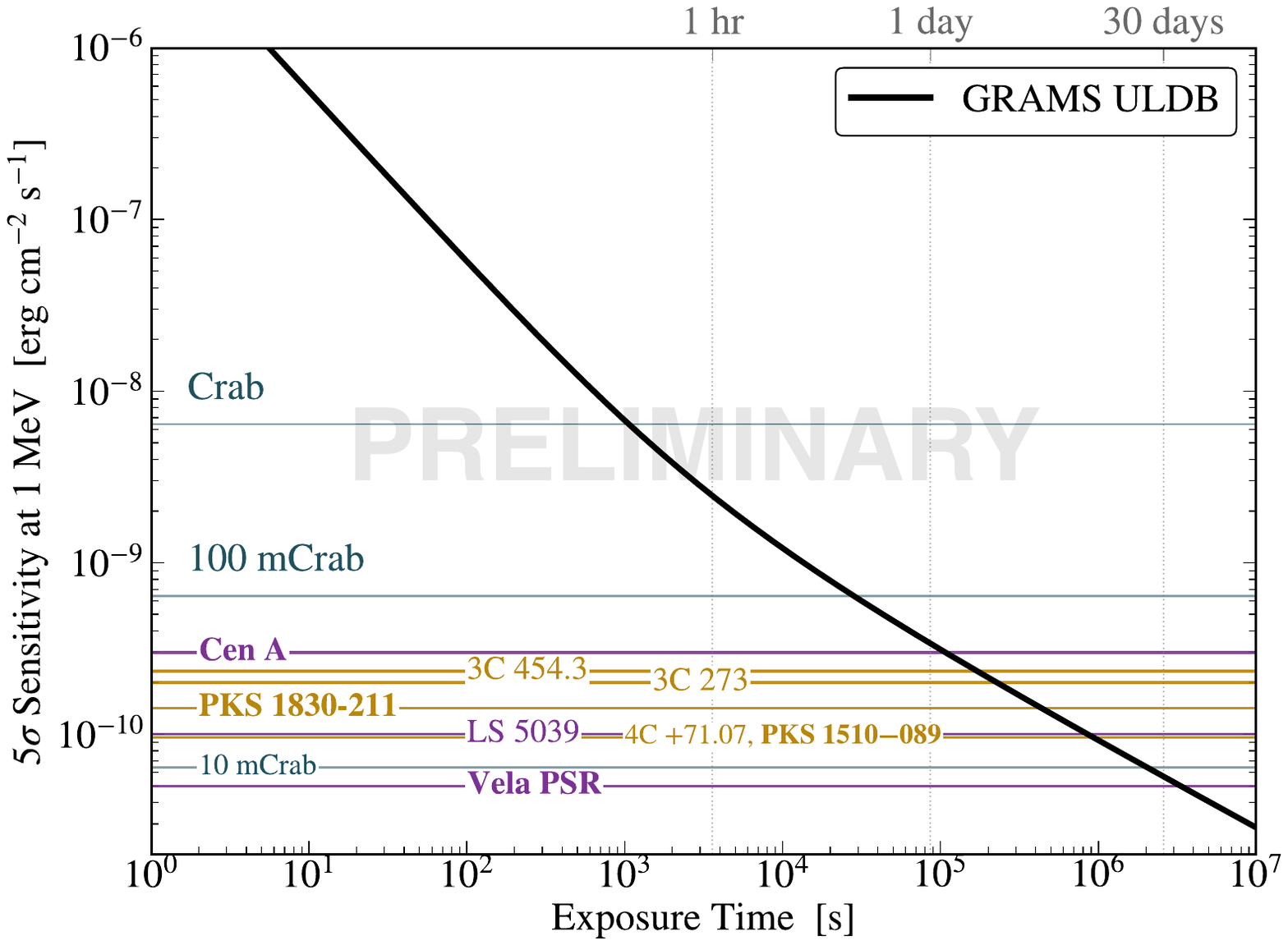}
    \caption{Preliminary simulated 5$\sigma$ continuum sensitivity at 1 MeV as a function of on-source exposure time for a pGRAMS-scale detector at balloon altitude. Horizontal lines indicate the 1 MeV fluxes of the brightest steady-state sources.}
    \label{fig:5sigma}
\end{figure}

To estimate the sensitivity of a pGRAMS-scale detector on a ULDB flight, we simulate its response using the Geant4-based framework GramsSim~\cite{GramsSim}. We uniformly inject $10^{6}$ photons from $10^{-3}$ to $10^{4}~\mathrm{MeV}$ on-axis onto a detailed simulated $30\times30\times20~\mathrm{cm}^3$ detector geometry. Compton events with $\geq$3 scatters in the active volume are selected and used to compute the effective area. We then assume a 50\% event-reconstruction efficiency based on \cite{reco}. In Figure~\ref{fig:5sigma} we present the resulting projected continuum sensitivity (5$\sigma$) at 1 MeV as a function of on-source exposure time, assuming 10\% energy resolution, a 5$^\circ$ event-selection cone, and atmospheric and albedo photons as the main source of background \cite{expacs}. The instrument is assumed to observe on-axis at balloon altitude (30~km) with atmospheric transmission of $\simeq 0.8$. 

Overlaid on Figure~\ref{fig:5sigma} are the fluxes of a few known bright MeV sources, illustrating how a pGRAMS-scale detector could potentially exceed COMPTEL's sensitivity (Figure~\ref{fig:mevgap}), detecting the Crab at 5$\sigma$ in $\lesssim$ 20 minutes. Several energetic blazars and the prominent gamma-ray binary LS~5039 could be detected with two weeks of on-source exposure. Scaling up to a $1.4\times1.4\times0.2$~m$^3$ balloon-borne detector is anticipated to improve on COMPTEL's sensitivity by an order of magnitude ($\sim10^{-11}$~erg~cm$^{-2}$~s$^{-1}$), and a satellite mission by an additional order of magnitude ($\sim10^{-12}$~erg~cm$^{-2}$~s$^{-1}$) \cite{gramspaper}. These gains in sensitivity will greatly expand the number of detected MeV emitters. Work from \cite{urushihara} and \cite{tsuji} cross-matching Swift-BAT and Fermi-LAT catalogs already predicts 193 point sources brighter than $10^{-11}$~erg~cm$^{-2}$~s$^{-1}$ from 1--10~MeV, highlighting the immediate discovery potential of future GRAMS missions.

\label{sec:simulation}

Detailed sensitivity studies incorporating event reconstruction, measured instrument response functions, and detector systematics will be presented in a forthcoming publication.

\section{Summary}
The MeV band remains the least explored window in gamma-ray astronomy, despite its central importance to understanding multi-messenger transients, cosmic-ray acceleration, and nucleosynthesis. The GRAMS project presents a low-cost and scalable LArTPC approach to Compton imaging that can achieve effective areas large enough to substantially expand our understanding of the MeV universe. Following a successful engineering balloon flight in 2023 and beamline tests in 2025, the GRAMS collaboration is now integrating the pGRAMS prototype detector for a balloon flight in 2027. Preliminary simulations indicate that a pGRAMS-scale detector on a ULDB flight could detect the Crab in $\lesssim$ 20 minutes, and larger balloon and satellite instruments are anticipated to improve on COMPTEL's sensitivity by one and two orders of magnitude, respectively. GRAMS is thus strongly positioned as a viable next-generation mission to uncover the MeV sky.

\printbibliography[title={References}]

\end{document}

\typeout{get arXiv to do 4 passes: Label(s) may have changed. Rerun}